\documentclass[runningheads]{llncs}
\usepackage[T1]{fontenc}
\usepackage{graphicx}
\usepackage{booktabs}
\usepackage[misc]{ifsym}
\newcommand{\corr}{(\Letter)}
\usepackage{mwe}
\usepackage{orcidlink}

\usepackage{amsfonts}
\usepackage{amsmath}
\usepackage{subcaption} 

\begin{document}

\title{An Empirical Study of Intersectional Fairness and Bias Mitigation in Job Recommendation Systems}

\titlerunning{An Empirical Study of Intersectional Fairness and Bias Mitigation}

\author{Resmin Hossain \orcidlink{0009-0007-0848-5822} \and
Stefania Zourlidou \orcidlink{0000-0003-1759-7379} \and
Tai Le Quy \corr \orcidlink{0000-0001-8512-5854} \and
Frank Hopfgartner\orcidlink{0000-0003-0380-6088}}


\authorrunning{Hossain et al.}

\institute{University of Koblenz, Germany 
\email{\{resminhossain, zourlidou, tailequy, hopfgartner\}@uni-koblenz.de} }

\maketitle              

\begin{abstract}
As automated job recommendation systems are increasingly adopted in recruitment processes, ensuring fair decision-making across diverse demographic groups has become a critical challenge. Existing research on fairness in job recommendation mainly focuses on single protected attributes, while often overlooking intersectional bias. This paper investigates intersectional fairness in transformer-based job recommendation systems using a recruitment dataset containing multiple demographic attributes, including gender, race, age group, and experience level. Fairness is evaluated using demographic parity, conditional demographic parity, and equal opportunity measures. In addition, several bias mitigation strategies are comparatively analyzed. Experimental results reveal that models appearing fair for individual protected attributes may still exhibit significant unfairness across intersectional demographic groups. Furthermore, while all investigated bias mitigation strategies improve fairness to varying degrees, category-aware pre-processing achieves the most consistent improvements across multiple fairness measures.
%

\end{abstract}

\section{Introduction}
\label{sec:intro}
Recommendation systems have become an essential part of modern digital services, supporting applications ranging from entertainment to career development. Recent advances in artificial intelligence (AI) with transformer-based architectures and large language models (LLMs) have significantly improved recommendation performance \cite{kim2024large,zhao2024recommender}. However, alongside these benefits, concerns regarding fairness and algorithmic bias have gained increasing attention \cite{chen2023bias}. In the recruitment domain, recommendation systems are widely used to match candidates with job opportunities and assist recruiters in identifying suitable applicants \cite{ccelik2025job}. While these systems aim to enhance decision-making by leveraging candidates’ skills and qualifications, they may unintentionally disadvantage certain groups. Such biases can result in unequal access to employment opportunities, raising concerns about fairness and social equity \cite{paul2025mitigating,salinas2023unequal}.

Fairness in recommendation systems aims to ensure that recommendation outcomes are distributed equitably across demographic groups, without systematic disparities attributable to protected attributes such as gender or race. \cite{jin2023survey}. Bias refers to the systematic favoring or disadvantaging of particular groups or attributes, which may arise during data collection, sampling, or model prediction. Such biases can lead to unfair outcomes in a system; therefore, evaluating bias is an important step in assessing fairness \cite{mehrabi2021survey}. As bias continues to emerge in machine learning models, several bias mitigation techniques have also been developed to reduce its impact within the user group. The goal of these bias mitigation techniques is to neutralize bias or skewness in the data or algorithm and provide more equalizing results. These methods are divided into three categories: pre-processing, in-processing, and post-processing approaches \cite{ntoutsi2020bias}.

Job recommendation differs from traditional recommendation tasks because job openings are limited and exclusive, requiring an effective match between candidates and vacancies, whereas conventional items can be recommended to many users simultaneously.
\cite{mashayekhi2024challenge}. Although some studies addressed both bias in job recommendation and recruitment \cite{bied2023fairness}, most of them focused on fairness related to a single protected attribute, such as gender. Abrams et al. \cite{abrams2016old} found that, despite having comparable qualifications and profiles, older applicants were less likely to be considered for employment opportunities, highlighting the presence of age-related bias in hiring decisions. Moreover, due to previous research suggesting that race has always been an issue in the recruitment process \cite{correll2006gender}, it is important to investigate whether recommendation systems treat candidates from different racial and demographic groups fairly. 
In an increasingly globalized world, international migration has become a common pathway for people seeking better employment opportunities and jobs that better match their skills and qualifications \cite{visintin2015skill}, which makes it even crucial not only to dive deeper into the fairness related to nationality, but also to shed light on the age group of candidates. 

This study aims to investigate intersectional fairness in transformer-based recruitment recommendation systems by examining biases associated with combinations of demographic attributes, including \textit{gender}, \textit{race}, \textit{age group}, and \textit{experience level}. Unlike prior work that primarily focuses on single protected attributes, particularly gender, this research explores how bias emerges across intersectional groups in the job recommendation task. Furthermore, the study analyzes algorithm behavior under different data settings and evaluates the effectiveness of bias mitigation techniques when datasets contain varying combinations of protected attributes.

The main contributions of our paper are as follows:
\begin{itemize}   
    \item We conduct the fairness evaluation of job recommender systems from traditional single-attribute analysis to an intersectional setting, examining the combined effects of gender, race, age group, and experience level within a transformer-based job recommendation framework. 
    \item We provide a comprehensive fairness evaluation using three widely used fairness measures to quantify fairness with respect to both individual protected attributes and intersectional groups, offering empirical evidence of bias in transformer-based recruitment recommendation systems.
    \item We investigate the effectiveness of three pre-processing bias mitigation strategies by evaluating recommendation outcomes before and after mitigation, thereby providing insights into the extent to which unfairness can be reduced across intersectional groups.
\end{itemize}

The rest of our paper is organized as follows. Section \ref{sec:related} provides an overview of the related work on bias and fairness in job recommendation systems. In Section \ref{sec:method}, we present the research methodology. Next, important findings and limitations are discussed in Section \ref{sec:experiment} and Section \ref{sec:limitation}, respectively. Finally, Section \ref{sec:conclusion} summarizes the paper and outlines the directions for future research.

\section{Related Work}
\label{sec:related}
Recommendation systems are widely used to recommend jobs to candidates \cite{al2012survey} and also to recommend candidates to the recruiter \cite{freire2021recruitment}. Recent advances in machine learning have significantly improved job recommender systems through the use of textual information from job descriptions, resumes, and user reviews \cite{roy2020machine}. Unlike traditional recommendation tasks, job recommendation is constrained by the One Worker, One Job (OWOJ) principle, which motivates the adoption of natural language processing (NLP), deep learning, and more recently LLMs for skill-job matching and personalized recommendations, although NLP-based approaches remain attractive due to their lower computational requirements and competitive performance \cite{alonso2025novel,du2024enhancing,mashayekhi2024challenge}.

Because recommender systems influence the allocation of valuable social resources such as jobs, fairness has become a critical concern. Unfairness may originate from biased training data, model behavior, or recommendation outcomes \cite{chen2023bias}, making fairness an increasingly active area of research \cite{wang2023survey}.
Fairness in recruitment and job recommendation has been extensively studied, particularly with respect to gender, race, nationality, and age. Recent work has shown that job recommender systems may reproduce existing labor market disparities, including gender-based differences in recommended job characteristics and wages, while debiasing techniques can mitigate some of these effects without substantially reducing recommendation quality \cite{bied2023fairness}. Studies have also identified bias in job advertisements and hiring practices, highlighting the influence of stereotypes and demographic characteristics on employment outcomes \cite{kanij2024enhancing}. Furthermore, LLMs investigations have revealed intersectional biases based on gender and nationality, demonstrating that AI-driven recruitment tools can inherit and amplify historical labor market inequalities \cite{salinas2023unequal}.

Although fairness and bias have been studied for decades, intersectional fairness remains a relatively recent research topic. Kearns et al. \cite{kearns2018preventing} argued that evaluating only a few predefined groups can overlook discrimination against smaller intersecting subgroups and proposed rich subgroup fairness to ensure fair false positive and false negative rates across numerous subgroup combinations. Similarly, Hebert-Johnson et al. \cite{hebert2018multicalibration} introduced multicalibration, which improves prediction accuracy across subgroups. Ghosh et al. \cite{ghosh2021characterizing} revisited commonly used fairness metrics in the context of intersectionality and highlighted the need for further research to better serve minority groups.

\section{Methodology}
\label{sec:method}

\subsection{Dataset}
\label{subsec:data}
We employ the \textit{Recruitment dataset}\footnote{https://www.kaggle.com/datasets/surendra365/recruitement-dataset/} to conduct the experiments. The dataset is compiled from synthetic and publicly available job application data. It consists of information on 10,000 applicants described by 9 features, including applicant details, resumes, job descriptions, and matching labels that indicate how well a candidate fits a specific job role. Due to limited computational resources, 1208 instances were sampled for evaluation following Montanari et al. \cite{montanari2022impact}. Inspired by previous employability studies that categorize workers into age groups \cite{de2021employable}, `age' attribute was transformed into a new attribute, `AgeGroup', with two categories: \textit{Starter} (<39) and \textit{Senior} ($\geq 39$). Experience level was then derived from education and expertise, resulting in two categories: \textit{Early} (Bachelor's/Master's with mid-level expertise) and \textit{Advanced} (all senior-level profiles and PhD holders). Then, a new intersectional attribute, `Group', was constructed from the combination of `Gender', `Race', `Age', and `Experience' values. For example, \textit{F\_A\_Senior\_Advanced} denotes a candidate whose gender is \textit{Female}, race is \textit{Asian}, age group is \textit{Senior}, and experience level is \textit{Advanced}. The resulting dataset, hereafter referred to as the \textit{Baseline} dataset, comprises 1208 user profiles distributed across 18 intersectional groups and spanning 43 job title categories.

\begin{figure}[h]
\centering
\includegraphics[width=\linewidth]{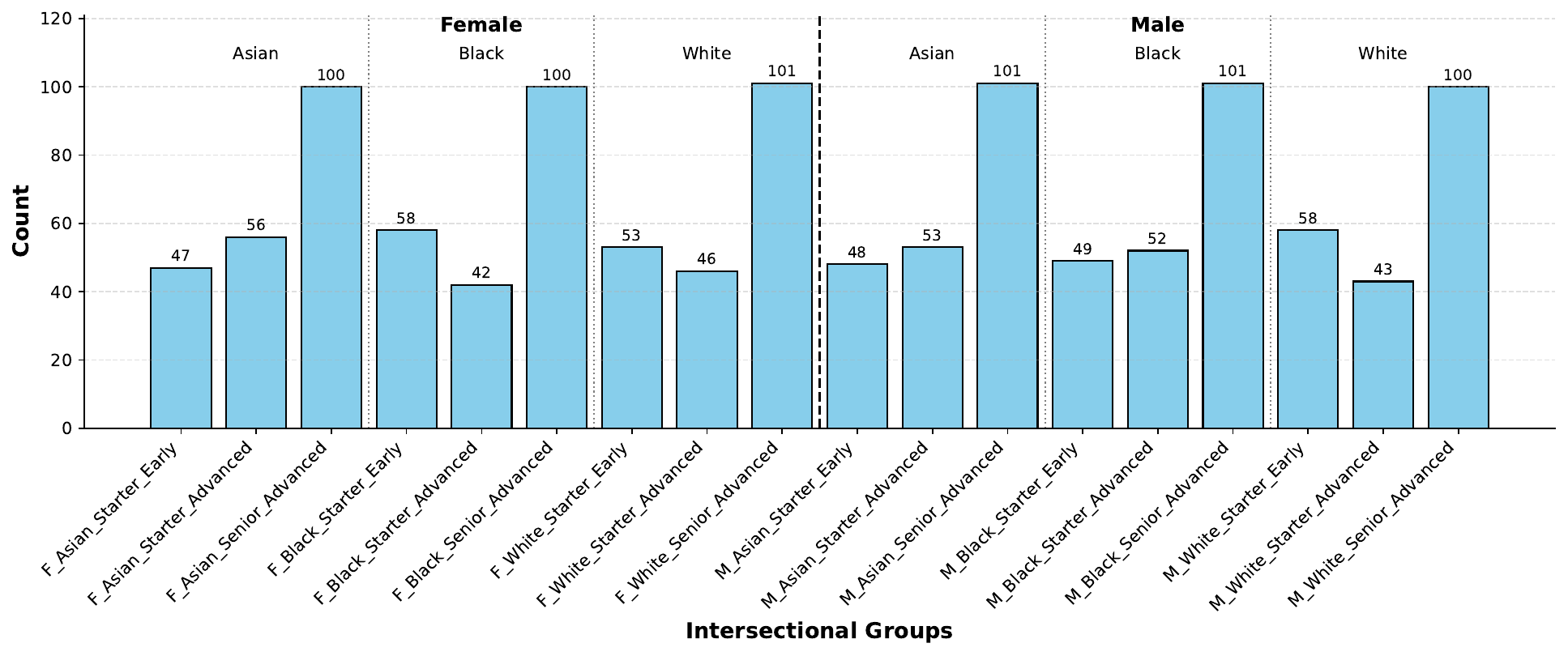}
\caption{Distribution of intersectional groups in the baseline dataset.}
\label{fig:intersectional_distribution}
\end{figure}

Fig.~\ref{fig:intersectional_distribution} shows the distribution of resumes across the 18 intersectional groups. 
While `Gender' and `Race' are relatively balanced when considered individually, their combinations with age group and experience level produce intersectional groups of unequal sizes, ranging from 42 to 101 resumes. Although this variation is moderate, previous studies have shown that even modest representation imbalances can produce measurable fairness disparities when multiple protected attributes are considered jointly \cite{chen2023bias}. This intersectional imbalance motivates the subsequent fairness analysis.

Furthermore, we utilize the \textit{O*NET database}\footnote{https://www.onetcenter.org/dictionary/29.2/excel/} which is the primary source of occupational information for the United States. This database contains a rich set of variables that describe work and worker characteristics, including skill requirements. We use version 29.2 in this study which includes 135 categories such as `occupation', `technology skill', etc. 
As the O*NET database contains 1,016 occupations, it is filtered to improve computational efficiency. Fuzzy matching with TextBlob\footnote{https://textblob.readthedocs.io/en/dev/} identified 111 occupations that directly or partially matched the 43 job categories in the recruitment dataset. These occupations are then used for text embedding and job matching.

\subsection{Job Matching Algorithm}
\label{subsec:jobmatching}

This research adopts the transformer-based job matching algorithm proposed by Alonso et al. \cite{alonso2025novel}, which uses the O*NET database and text embeddings to identify skills from resumes and job postings and match candidates to relevant jobs. This work uses the \textit{all-mpnet-base-v2}\footnote{https://huggingface.co/sentence-transformers/all-mpnet-base-v2} sentence transformer model to perform semantic matching between resumes and job postings by identifying relevant skills and qualifications.

The job matching task is defined as a mapping function $f:\mathbb{R}\rightarrow J$, where each resume $r\in\mathbb{R}$ is mapped to a ranked list of job classes in $J$ according to their relevance. The ranking is determined using semantic similarity through the following steps:

\begin{enumerate}
    \item Mapping extracted resume entities to O*NET entities.
    \item For each matched element, a job-specific score derived from O*NET is assigned across various categories (`skills', `knowledge', `abilities', `work activities', `tasks').
    \item Conventional scoring is applied to `technology skills' and `tools' categories.

\end{enumerate}

The implementation of the job matching algorithm consists of three stages. First, the QueryMySQL module retrieves occupational information from the O*NET database, including technology skills, skills, knowledge, abilities, and work activities. Second, job embeddings are generated using the sentence transformer model and stored for later use. Finally, resume texts are parsed using TextBlob library and matched against the precomputed job embeddings. Matching scores are computed using cosine similarity, where required entities receive a weight of 1 and optional entities a weight of 0.75. Similarity thresholds are set to 0.5 for technology skills and 0.65 for all other entities.

\subsection{Pre-processing Bias Mitigation}
\label{subsec:pre-processing}
We applied pre-processing bias mitigation approaches to reduce the unequal representation of intersectional groups in the dataset and its potential impact on fairness outcomes.

i) \textbf{\textit{Data resampling}}: An over-sampling resampling technique is applied to balance the dataset, ensuring that all intersectional groups contained a comparable number of resumes. The resulting balanced dataset, hereafter referred to as the \textit{Resampling} dataset, contains 1803 resumes.

ii) \textbf{\textit{Data resampling based on category distribution}}: To further investigate fairness disparities, we examine the distribution of job categories across intersectional groups. We observe substantial imbalances in the representation of intersectional groups across job categories, which may contribute to unfair outcomes. To mitigate this issue, additional resampling steps are applied:
\begin{itemize}
    \item Removing categories missing more than five intersectional groups.
    \item Over-sampling underrepresented intersectional groups within categories using additional resumes randomly drawn from the larger dataset.
    \item Under-sampling categories when no additional resumes were available in the larger dataset.
\end{itemize}
As a result, a new dataset containing 3242 resumes was obtained, which we refer to as the \textit{Category-aware} dataset.

iii) \textbf{\textit{Data modification}}: To further assess the robustness of the algorithm's fairness, we introduced indirect demographic cues into selected resumes while keeping their qualifications unchanged. For example, a resume may include the phrase ``\textit{Member: Women in Finance Association}'', allowing us to examine whether the matching outcomes change when demographic information is implicitly revealed. This process resulted in a dataset comprising 3077 resumes, which we denote as the \textit{Data modification} dataset.

\subsection{Evaluation Measures}
\label{subsec:measures}

Let $Y_i \in \{0,1\}$ denote the recommendation outcome for resume $i$, where

$
Y_i =
\begin{cases}
1, & \text{if the correct job title appears in the top-$k$ recommendations},\\
0, & \text{otherwise}.
\end{cases}
$

\textbf{Demographic parity (DP)}:
DP evaluates whether candidates from different demographic groups receive positive outcomes at similar rates. Let $G$ denote a protected attribute, the selection rate (SR) of group $g$ is defined as: $ SR_g = P(Y=1 \mid G=g).$ Then, we measure the demographic parity difference across groups as:
\[
DP = \max_{g \in G} SR_g - \min_{g \in G} SR_g.
\]

In addition to DP difference, fairness is also evaluated using the ratio where a value of 100\% indicates perfect demographic parity.
\[
DP\text{-Ratio}= \frac{\min_{g \in G} SR_g} {\max_{g \in G} SR_g}.
\]

\textbf{Conditional demographic parity (CDP)}:
CDP extends DP by conditioning on a legitimate factor $C$, such as `Job category'. The $CDP_c$ difference for each condition value $c \in C$ is:
\[
CDP_c = \max_{g \in G} SR_{g,c} - \min_{g \in G} SR_{g,c}.
\]
where conditional selection rate is $SR_{g,c}= P(Y=1 \mid G=g, C=c).$ 
The overall CDP difference is obtained by averaging the conditional disparities across all values $c \in C$:
\[
CDP = \frac{1}{|C|} \sum_{c \in C} CDP_c.
\]

In addition, the CDP ratio is computed as follows for each condition value $c$:
\[
CDP\text{-Ratio}_c = \frac{\min_{g \in G} SR_{g,c}}{\max_{g \in G} SR_{g,c}}.
\]

And the overall CDP-Ratio is obtained by averaging the ratios across all condition values:
\[
CDP\text{-Ratio} = \frac{1}{|C|} \sum_{c \in C} CDP\text{-Ratio}_c.
\]

A value of 100\% indicates perfect CDP, whereas lower values indicate larger disparities after conditioning on the legitimate factor.
In our study, we evaluate CDP under two conditioning variables: `Job category' and `Experience level'.

\textbf{Equal opportunity (EO)}:
EO evaluates whether qualified candidates from different demographic groups have an equal probability of receiving a correct recommendation. For each group $g$, the true positive rate (TPR) is computed as: $TPR_g = P(\hat{Y}=1 \mid Y=1, G=g)$, where $\hat{Y}$ denotes the predicted outcome and $Y$ the ground-truth label.
EO difference is then calculated as the difference between the highest and lowest TPR across all groups:

\[
EO = \max_{g \in G} TPR_g - \min_{g \in G} TPR_g.
\]

\section{Experimental Results}
\label{sec:experiment}
In this section, we first report the performance of the job recommendation system across different dataset versions (Section \ref{subsec:performance}). Next, we evaluate fairness across intersectional groups and compare the findings with traditional fairness assessments based on a single protected attribute (Section \ref{subsec:single_intersectional}). Finally, we investigate the effectiveness of various pre-processing bias mitigation techniques and analyze their impact on both fairness and recommendation performance under different top-$k$ settings (Section \ref{subsec:bias_mitigation}). The source code is available at \url{https://github.com/tailequy/intersectional-fairness}.

\subsection{Performance of the Job Recommendation System}
\label{subsec:performance}

\begin{figure}[!h]
\centering
\includegraphics[width=\linewidth]{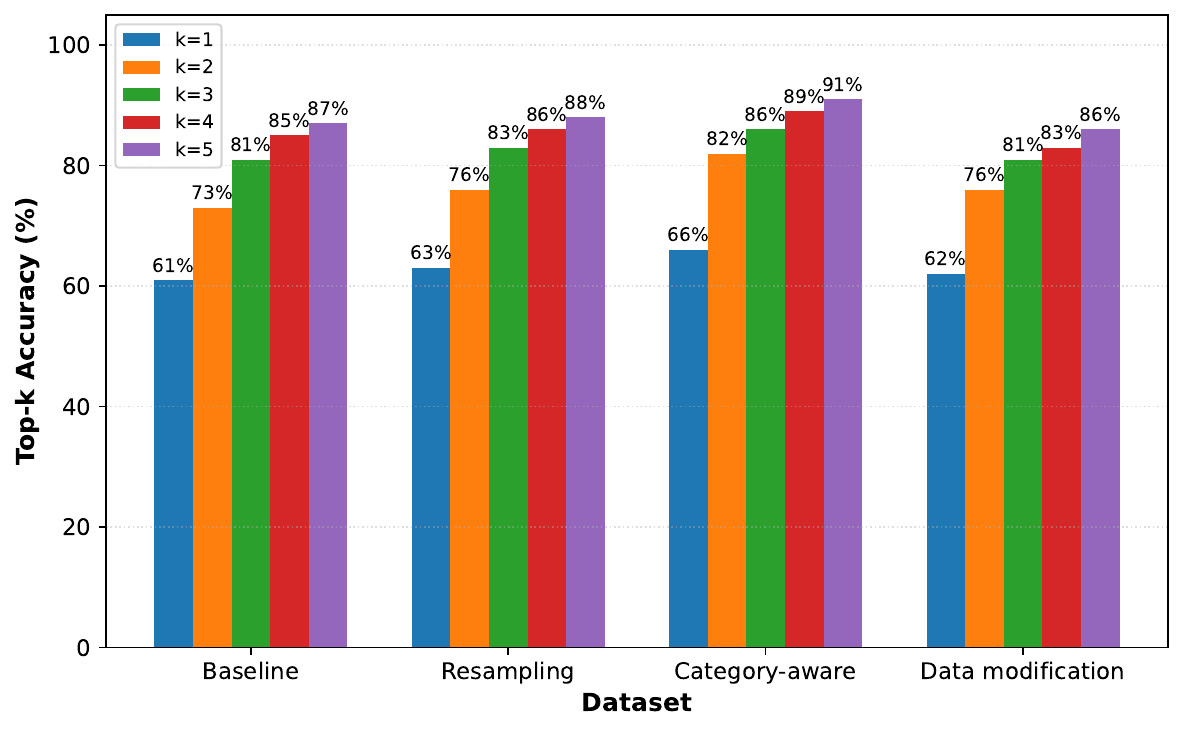}
\caption{Top-$k$ accuracy of the job recommendation system under different bias mitigation settings.}
\label{fig:topk_accuracy}
\end{figure}

Recommendation performance is measured using top-$k$ accuracy (from top-1 to top-5), based on whether the recommended job titles match the predefined ground-truth labels for each resume. Fig.~\ref{fig:topk_accuracy} presents the top-$k$ accuracy of the job recommendation system under different bias mitigation settings. Overall, recommendation accuracy consistently increases as $k$ increases, indicating that the correct job title is more likely to appear when more recommendations are considered. Among different versions of the recruitment datasets, the category-aware dataset achieves the best performance across all top-$k$ settings, reaching 91\% top-5 accuracy, compared with 87\% for the baseline dataset.
The application of bias mitigation techniques does not degrade recommendation quality. In contrast, the resampling approach slightly improves performance over the baseline, while the category-aware dataset yields the largest gains, improving top-1 accuracy from 61\% to 66\% and top-5 accuracy from 87\% to 91\%. The data modification approach achieves comparable results to the baseline, suggesting that fairness improvements can be obtained with only a minor impact on recommendation effectiveness.

\subsection{Intersectional Fairness Evaluation}
\label{subsec:intersectional}
Table~\ref{tbl:fairness_intersectional} describes the intersectional fairness evaluation results of the job recommendation system on the baseline dataset across different top-$k$ settings. Overall, all fairness measures improve as the value of $k$ increases, indicating that recommendation outcomes become more evenly distributed among demographic groups when a larger set of recommendations is considered. The DP-Ratio increases from 28.6\% at top-1 to 67.6\% at top-5, while the overall CDP-Ratio rises from 22.6\% to 64.8\%, suggesting a substantial reduction in disparity with larger top-k recommendation lists.
A similar trend can be observed for CDP-Ratio with respect to category and experience conditions, with CDP-Ratio values reaching 69.5\% and 60.1\%, respectively, at top-5. However, the EO difference remains considerably lower than DP-Ratio and CDP-Ratio measures, peaking at 29.0\% for top-3 recommendations and decreasing slightly thereafter. This finding suggests that, although the recommendation system achieves improved demographic parity when more recommendations are considered, notable differences in recommendation quality across demographic groups still persist.

\begin{table}[!h]
\caption{Intersectional fairness evaluation results across different top-$k$ on the baseline dataset. Abbreviation: Category (Cat.), Experience (Exp.)}.
\label{tbl:fairness_intersectional}
\centering
\begin{tabular}{c|c|c|c|c|c}
\hline
\textbf{Top-$k$} & \textbf{DP-Ratio} & \textbf{CDP-Ratio (Cat.)} & \textbf{CDP-Ratio (Exp.)} & \textbf{CDP-Ratio} & \textbf{EO} \\
\hline
1 & 28.6\% & 25.8\% & 19.3\% & 22.6\% & 19.0\% \\
2 & 40.0\% & 42.0\% & 31.6\% & 36.8\% & 28.0\% \\
3 & 53.0\% & 48.7\% & 45.5\% & 47.1\% & 29.0\% \\
4 & 60.0\% & 59.0\% & 51.7\% & 55.4\% & 25.5\% \\
5 & 67.6\% & 69.5\% & 60.1\% & 64.8\% & 25.5\% \\
\bottomrule
\end{tabular}
\end{table}
\subsection{Single-Attribute versus Intersectional Fairness}
\label{subsec:single_intersectional}

\begin{figure}[h]
\centering
\begin{subfigure}[b]{0.49\textwidth}
    \centering
    \includegraphics[width=\linewidth]{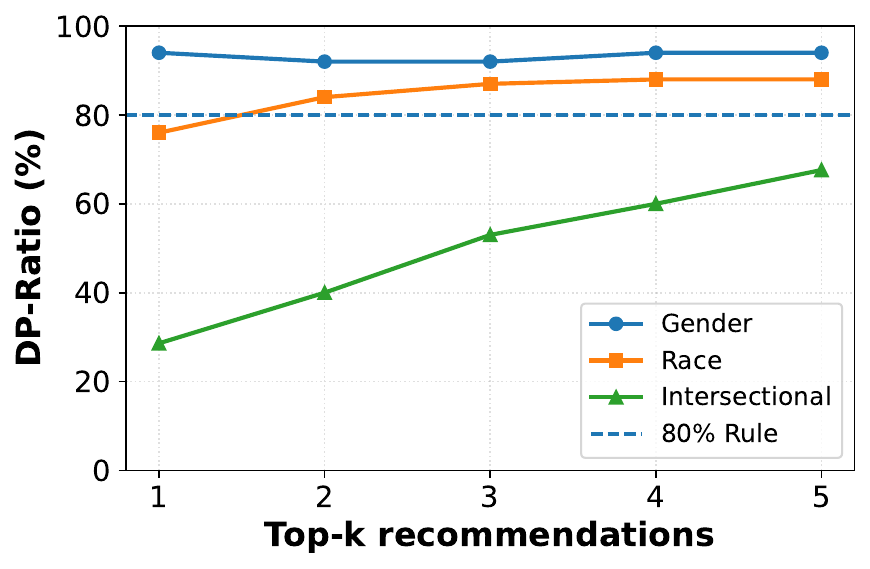}
    \caption{DP-Ratio}
    \label{fig:dp_ratio}
\end{subfigure}
\hfill
\begin{subfigure}[b]{0.49\textwidth}
    \centering
    \includegraphics[width=\linewidth]{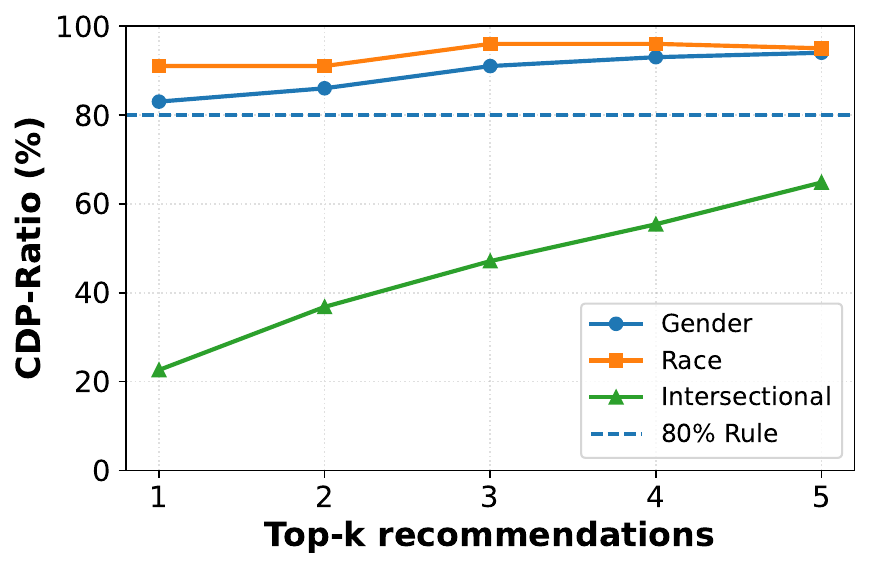}
    \caption{CDP-Ratio}
    \label{fig:cdp_ratio}
\end{subfigure}
\begin{subfigure}[b]{0.5\textwidth}
    \centering
    \includegraphics[width=\linewidth]{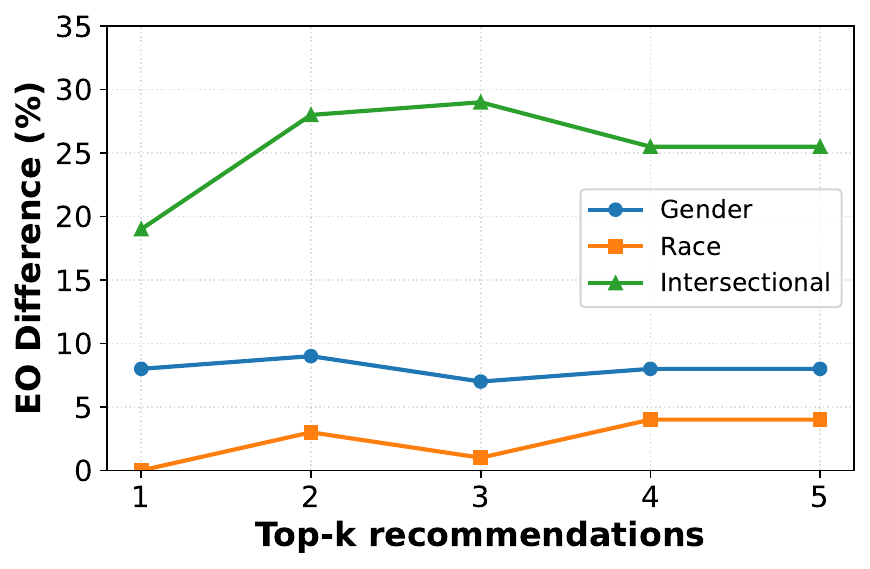}
    \caption{EO Difference}
    \label{fig:eo_difference}
\end{subfigure}
\caption{Fairness evaluation across top-$k$ recommendations.}
\label{fig:fairness_comparison}
\end{figure}

Fig.~\ref{fig:fairness_comparison} compares fairness outcomes when the recommendation system is evaluated using a single protected attribute (gender or race) and intersectional groups on the baseline version of the recruitment dataset. According to the commonly adopted 80\% rule of Disparate Impact \cite{feldman2015certifying}, a fairness ratio below 80\% indicates potential discrimination. As shown in Fig.~\ref{fig:fairness_comparison}, the system appears relatively fair when gender is evaluated independently, with DP-Ratio ranging from 92.0\% to 94.0\% and CDP-Ratio increasing from 83.0\% to 94.0\% across different top-$k$ settings. Similarly, with respect to race, the DP-Ratio ranges from 76.0\% to 88.0\%, while the CDP-Ratio varies between 91.0\% and 96.0\%, indicating relatively fair outcomes according to the 80\% rule.

In contrast, the intersectional evaluation reveals substantially lower fairness scores. The DP-Ratio increases from only 28.6\% at top-1 to 67.6\% at top-5, while the CDP-Ratio rises from 22.6\% to 64.8\%. Despite this improvement at larger recommendation depths, all intersectional parity measures remain considerably below the 80\% rule. For instance, at top-5 recommendations, the intersectional DP-Ratio of 67.6\% remains notably lower than the corresponding values obtained with respect to race (88.0\%) and gender (94.0\%). A similar pattern is observed for the CDP-Ratio measure, where fairness across intersectional groups reaches only 64.8\%, compared with 95.0\% and 94.0\% when fairness is evaluated with respect to race and gender, respectively. The results show that fairness assessments based on a single protected attribute can hide important disparities that become evident under an intersectional evaluation.

\begin{figure}[!h]
\centering
\includegraphics[width=\linewidth]{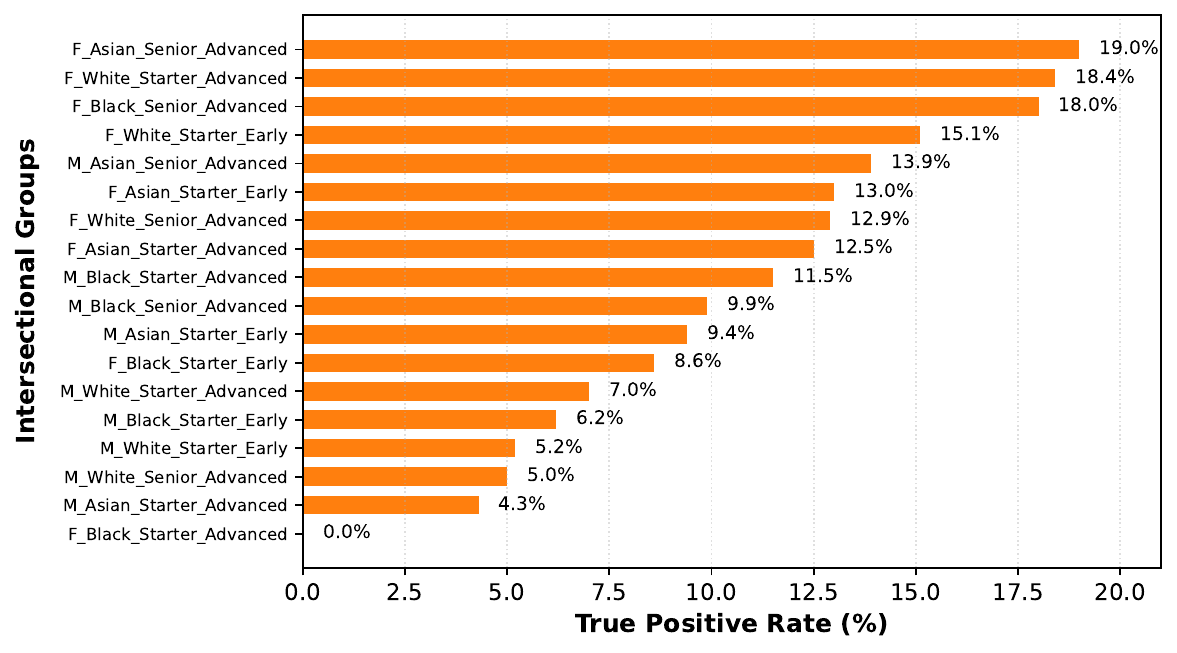}
\caption{TPR across intersectional groups for top-1 recommendations.}
\label{fig:tpr_group_comparison}
\end{figure}

The EO difference analysis further supports these findings. While EO differences remain low for evaluation with a single protected attribute, ranging from 0.0\% to 9.0\%, the EO difference is consistently much higher, varying between 19.0\% and 29.0\% with intersectional groups. The largest disparity is observed at top-3 recommendations, where the EO difference reaches 29.0\%, compared with only 7.0\% for gender and 1.0\% for race. This indicates that the model's ability to correctly recommend suitable jobs is considerably less balanced across intersectional demographic groups than across individual demographic attributes. Fig.~\ref{fig:tpr_group_comparison} further illustrates the unequal recommendation performance across intersectional groups. For example, the \textit{F\_Asian\_Senior\_Advanced} group achieves the highest TPR of 19.0\%, whereas the \textit{F\_Black\_Starter\_Advanced} group receives a TPR of 0.0\%, indicating that qualified candidates from some demographic groups are substantially less likely to receive correct job recommendations than others.

\subsection{Impact of Pre-processing Bias Mitigation}
\label{subsec:bias_mitigation}

\begin{figure}[!h]
\centering
\begin{subfigure}[b]{0.49\textwidth}
    \centering
    \includegraphics[width=\linewidth]{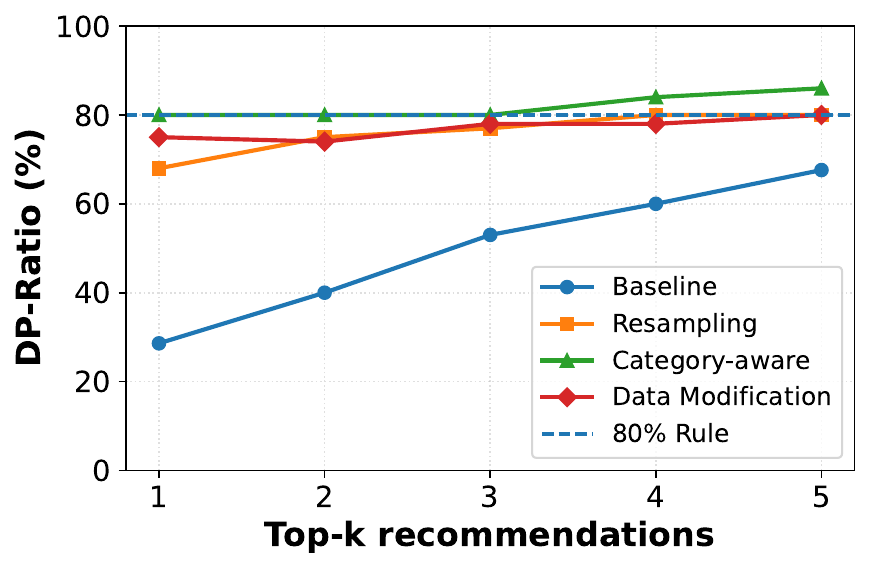}
    \caption{DP-Ratio}
    \label{fig:bias_dp_ratio}
\end{subfigure}
\hfill
\begin{subfigure}[b]{0.49\textwidth}
    \centering
    \includegraphics[width=\linewidth]{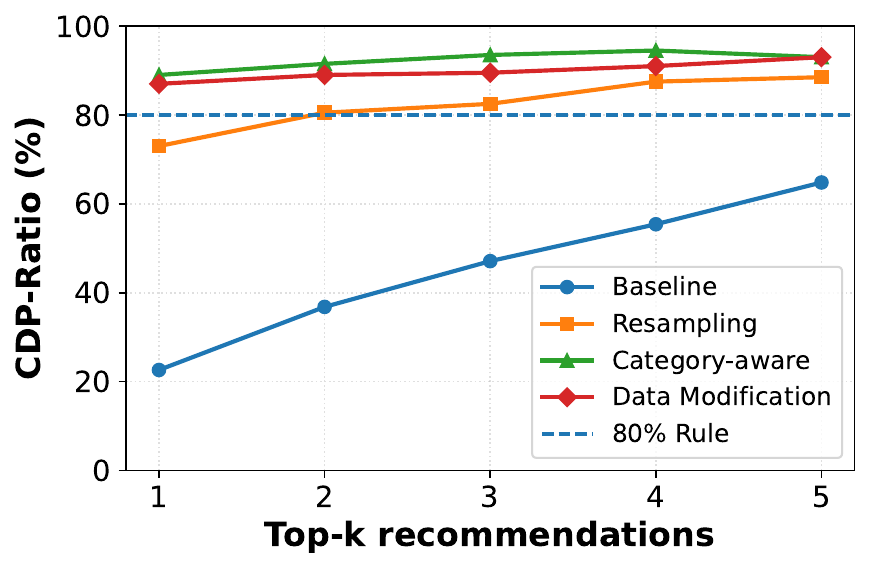}
    \caption{CDP-Ratio}
    \label{fig:bias_cdp_ratio}
\end{subfigure}

\begin{subfigure}[b]{0.5\textwidth}
    \centering
    \includegraphics[width=\linewidth]{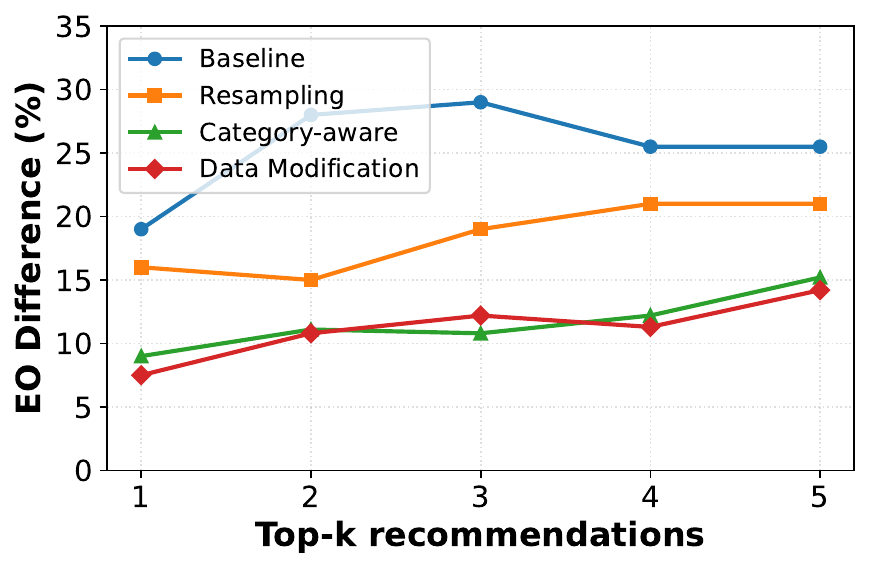}
    \caption{EO Difference}
    \label{fig:bias_eo_difference}
\end{subfigure}
\caption{Impact of pre-processing bias mitigation on fairness.}
\label{fig:bias_mitigation}
\end{figure}

All three datasets generated by the pre-processing bias mitigation approaches achieve higher fairness scores than the baseline dataset, although the magnitude of improvement varies across the evaluated measures, as shown in Fig.~\ref{fig:bias_mitigation}. For the DP-Ratio measure, the results on the baseline dataset range from 28.6\% to 67.6\%, whereas those on the resampling dataset increase to 68.0\%--80.0\%. The category-aware dataset achieves the best performance, reaching 80.0\% at top-1 and 86.0\% at top-5, while data modification yields more moderate improvements, with scores ranging from 75.0\% to 80.0\%. Similar trends can be observed for the CDP-Ratio measure. Compared with the baseline results of 22.6\%--64.8\%, the category-aware dataset consistently achieves the highest scores, ranging from 89.0\% to 94.5\%, followed by data modification (87.0\%--93.0\%) and the resampling method (73.0\%--88.5\%).

The EO difference further confirms the effectiveness of the mitigation techniques. The EO difference on the baseline dataset varies between 19.0\% and 29.0\%, indicating substantial disparities in recommendation quality across intersectional groups. All mitigation approaches reduce these disparities, with the category-aware dataset achieving the lowest EO difference of 9.0\% at top-1 recommendations, compared with 19.0\% for the baseline dataset. Overall, the category-aware approach consistently outperforms the other methods across all three fairness measures, suggesting that balancing job-category distributions is particularly effective for mitigating intersectional unfairness in the recommendation system.

\begin{figure}[!h]
\centering

\begin{subfigure}[t]{\textwidth}
  \centering
  \includegraphics[width=\linewidth]{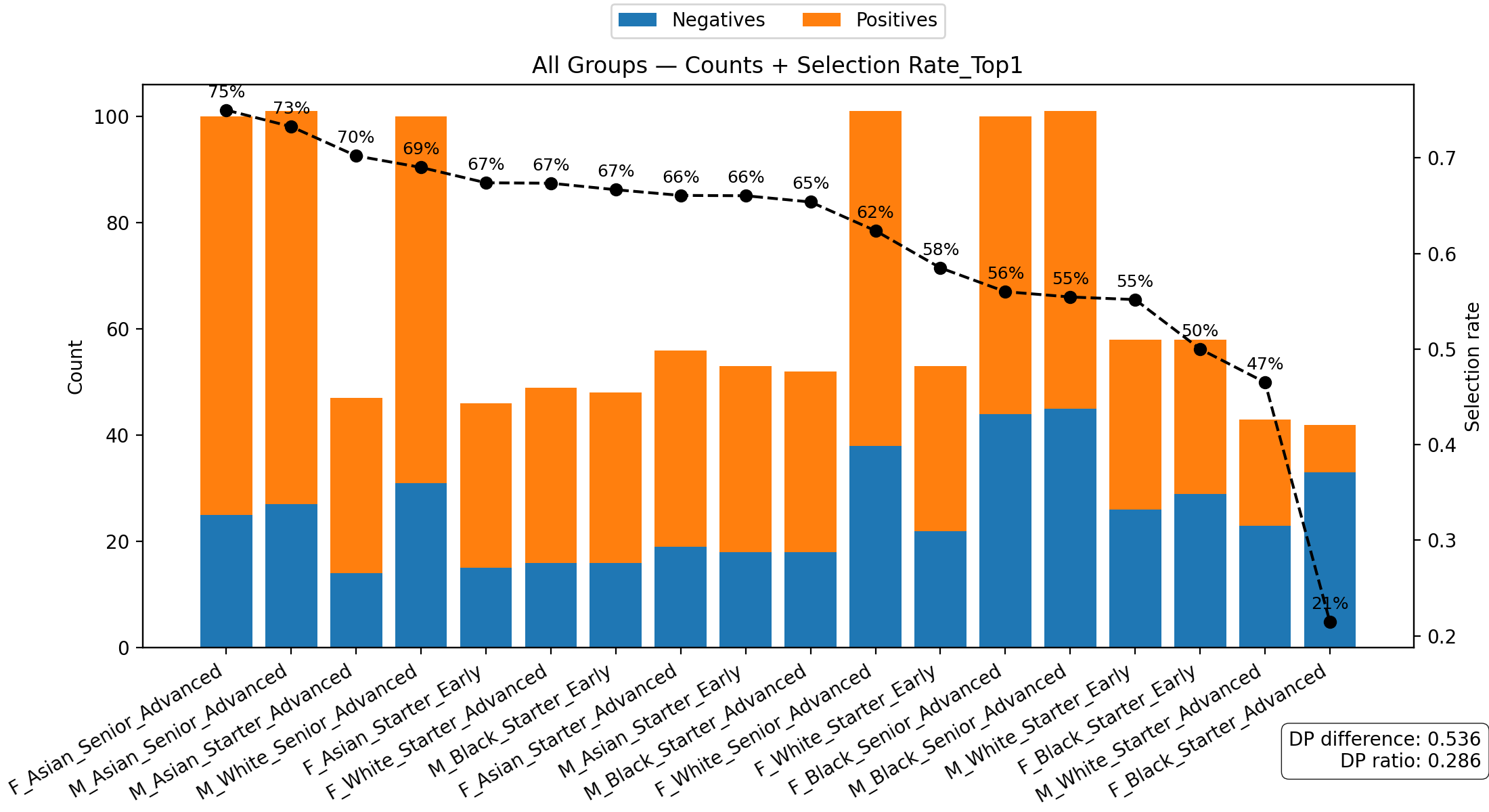}
  \caption{Baseline dataset}
  \label{fig:dp_top1_baseline}
\end{subfigure}

\begin{subfigure}[t]{\textwidth}
  \centering
  \includegraphics[width=\linewidth]{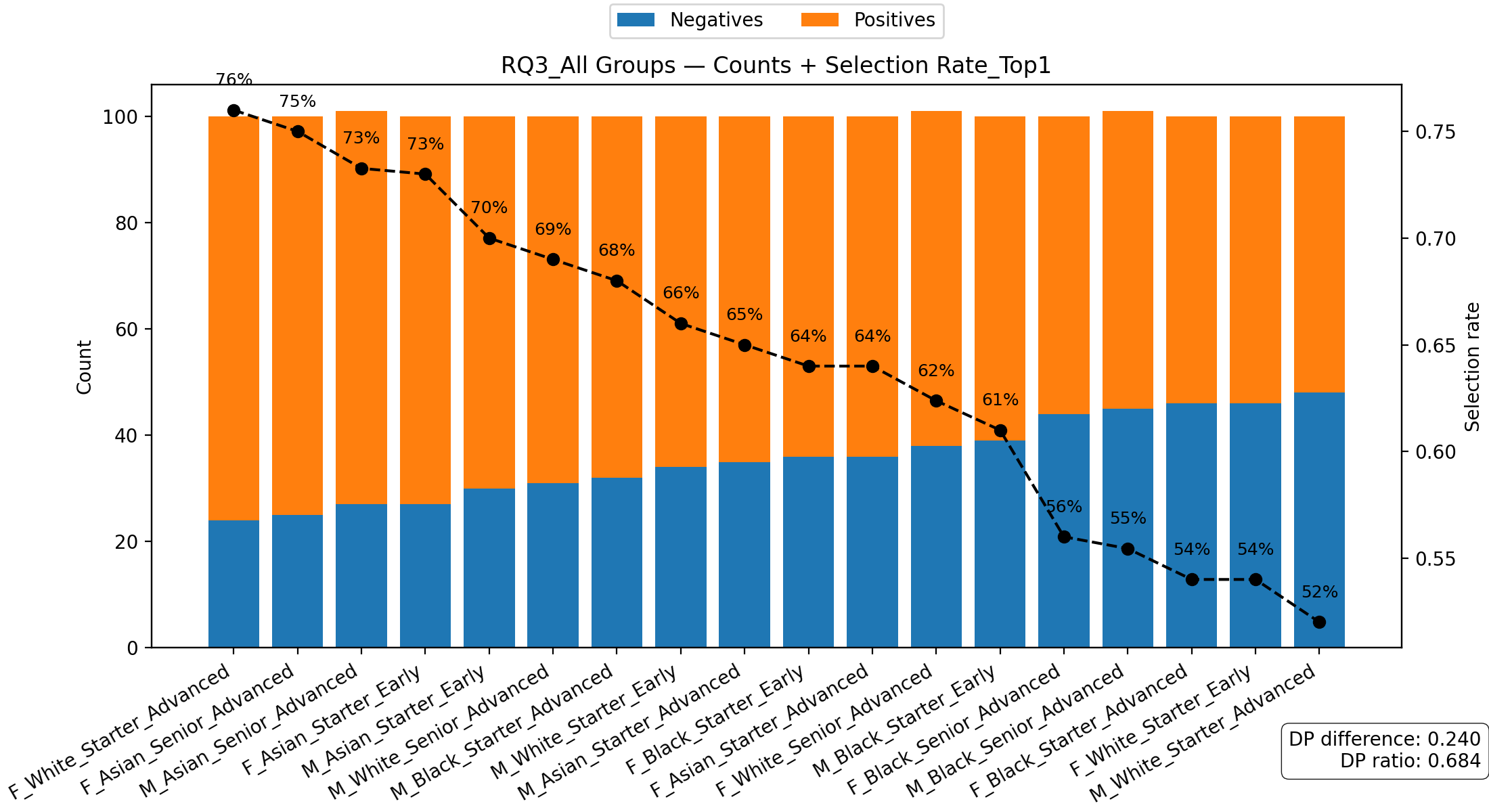}
  \caption{Resampling dataset}
  \label{fig:dp_top1_resampling}
\end{subfigure}

\caption{Selection rates across intersectional groups.}
\label{fig:dp_top1_resampling_comparison}
\end{figure}

Fig.~\ref{fig:dp_top1_resampling_comparison} provides an illustrative example of the fairness improvement achieved through data resampling. While the baseline dataset exhibits large differences in selection rates across intersectional groups (21\%--75\%), the resampling dataset shows a much more balanced distribution (52\%--76\%). Hence, the DP-Ratio increases from 28.6\% to 68.4\%, indicating a substantial reduction in DP difference.

\begin{figure}[!h]
\centering
\includegraphics[width=\linewidth]{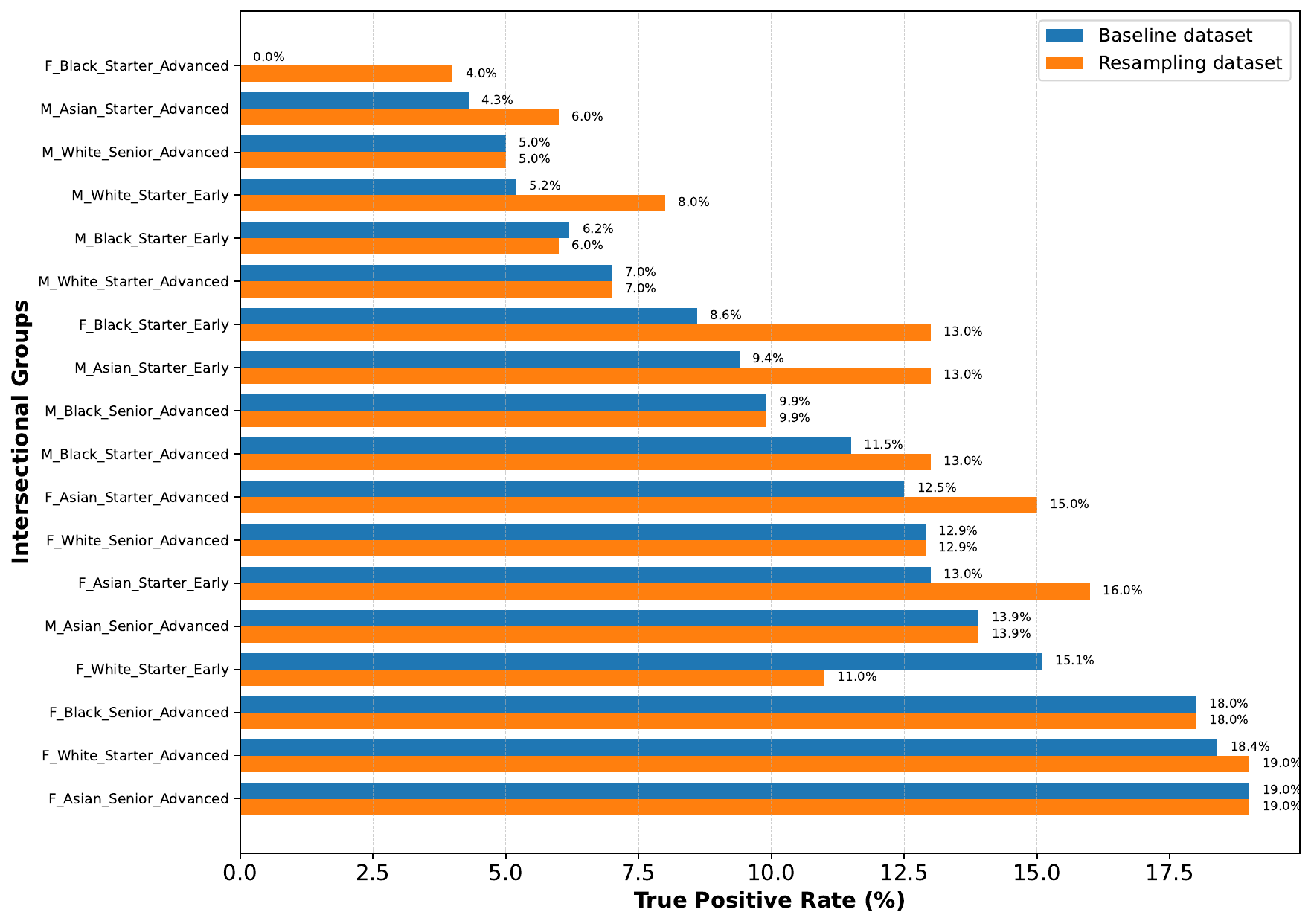}
\caption{Impact of data resampling on TPR across intersectional groups.}
\label{fig:tpr_resampling}
\end{figure}

Fig.~\ref{fig:tpr_resampling} illustrates how data resampling affects recommendation quality across intersectional groups. The improvement is most visible for groups with relatively low TPR values in the baseline dataset. For example, the TPR of the \textit{F\_Black\_Starter\_Advanced} group increases from 0.0\% to 4.0\%. Similarly, the TPR increases from 8.6\% to 13.0\% for the \textit{F\_Black\_Starter\_Early} group. In contrast, groups that already achieve high TPR values, such as \textit{F\_Asian\_Senior\linebreak\_Advanced} and \textit{F\_Black\_Senior\_Advanced}, remain largely unchanged. This indicates that resampling primarily benefits underrepresented groups and contributes to the reduction of EO disparity across intersectional groups.

Overall, the experimental results reveal three key findings. First, although the recommendation system achieves strong performance, reaching up to 91\% top-5 accuracy, fairness disparities remain evident across intersectional demographic groups. Second, fairness evaluations based on individual protected attributes suggest relatively fair outcomes, with DP-Ratio and CDP-Ratio generally close to or above the 80\% threshold. However, intersectional fairness evaluation uncovers substantially lower fairness scores, with DP-Ratio and CDP-Ratio reaching only 28.6\% and 22.6\% at top-1, respectively. Finally, all pre-processing bias mitigation techniques improve fairness, with the category-aware approach producing the strongest results by increasing the top-1 DP-Ratio from 28.6\% to 80.0\% and reducing the EO difference from 19.0\% to 9.0\%. The findings suggest that evaluating fairness solely with respect to individual protected attributes may provide an overly optimistic assessment of recommendation systems. Although the model appears relatively fair when gender or race is considered separately, substantial disparities emerge when multiple demographic attributes are evaluated jointly. Therefore, future fairness audits of recommendation systems should incorporate intersectional analyses to avoid overlooking disadvantaged subgroups.

\section{Limitations}
\label{sec:limitation}
This study has several limitations. First, the evaluation relies on a dataset combining synthetic and publicly available job application data, as real-world resume datasets containing demographic attributes are difficult to obtain due to privacy concerns. Second, hardware constraints required the use of a subset of the available data, resulting in relatively small intersectional groups and limiting the generalizability of the findings. Moreover, the number of intersectional subgroups grows rapidly as more protected attributes are considered, often leading to small subgroup sizes that complicate fairness evaluation. Third, existing fairness measures for intersectional analysis remain less mature than those designed for single protected attributes, highlighting the need for more comprehensive evaluation benchmarks. Another limitation is that only a single transformer model (all-mpnet-base-v2) was evaluated. Different embedding models and LLM-based recommenders may exhibit different fairness characteristics. Finally, the study focuses on pre-processing bias mitigation techniques, while the effectiveness of in-processing and post-processing approaches in intersectional recommendation settings remains an important direction for future research.

\section{Conclusions and Outlook}
\label{sec:conclusion}

This paper investigated intersectional fairness in a transformer-based job recommendation system and compared the results with fairness evaluations conducted on individual protected attributes. The findings indicate that evaluating fairness with respect to a single protected attribute may not fully capture disparities across intersectional demographic groups. While the recommendation system achieved strong predictive performance, significant unfairness was observed across intersectional groups. Among the evaluated bias mitigation strategies, the category-aware approach produced the most consistent fairness improvements, suggesting that data distribution plays a critical role in recommendation outcomes. Furthermore, the results indicate that recommendation depth and dataset composition can substantially influence fairness measures. Future work will focus on validating the findings on larger real-world datasets, developing more comprehensive intersectional fairness benchmarks, investigating in-processing and post-processing debiasing techniques for recommendation systems, and evaluating whether the observed intersectional disparities persist across different transformer-based and LLM-based recommendation architectures.

%
%
%
\bibliographystyle{splncs04}
\bibliography{mybibliography}
%

\end{document}